\documentclass[aps,12pt, preprint, notitlepage, superscriptaddress,noabbrev]{revtex4-2}

\makeatletter
\def\@hangfrom@section#1#2#3{\normalsize\@hangfrom{#1#2}#3}%
\def\@hangfroms@section#1#2{\normalsize#1#2}%
\makeatother

\RequirePackage[usenames, dvipsnames, x11names]{xcolor}
\usepackage{amsmath,amsfonts,amssymb,bm}
\usepackage{graphicx,color,soul}
\usepackage{dsfont}
\usepackage{enumerate}
\usepackage{multirow}

\usepackage{easyReview}

\usepackage[none]{hyphenat} 
\usepackage{tabularx}
\usepackage{booktabs}

\usepackage{hyperref}
\hypersetup{colorlinks=true,
                    linkcolor=blue,
                    urlcolor=blue,
                    citecolor=blue}

\renewcommand{\addcontentsline}[3]{}

\begin{document}
\raggedbottom
\setlength{\emergencystretch}{2em}

\title{La$_{5}$Ni$_{4}$O$_{10}$: a four-layer stack of infinite-layer nickelates}

\author{Yang Shen}
\author{Rong Mu}
\author{Guang-Ming Zhang}
\affiliation{State Key Laboratory of Quantum Functional Materials, ShanghaiTech University, Shanghai 201210, China}
\affiliation{School of Physical Science and Technology, ShanghaiTech University, Shanghai 201210, China}
\author{Gang Li}
\email{ligang@shanghaitech.edu.cn}
\affiliation{State Key Laboratory of Quantum Functional Materials, ShanghaiTech University, Shanghai 201210, China}
\affiliation{School of Physical Science and Technology, ShanghaiTech University, Shanghai 201210, China}
\affiliation{ShanghaiTech Laboratory for Topological Physics, ShanghaiTech University, Shanghai 201210, China}

\date{\today}
\begin{abstract}
The infinite-layer nickelates are the closest structural analogues of the cuprates: both families are built from square-planar MO$_2$ planes with a nominal $d^9$ configuration, and both superconduct through $d$-wave pairing.
Here we show that La$_5$Ni$_4$O$_{10}$, a bulk superconductor at ambient pressure, can be viewed as a four-layer stack of infinite-layer NiO$_2$ planes, a conclusion can be similarly extended to La$_4$Ni$_3$O$_{8}$ and La$_6$Ni$_5$O$_{12}$.
Although correlations mainly renormalize the Ni bands, they leave an interstitial electron pocket at the Fermi level.
As in infinite-layer nickelates, the interstitial states in La$_5$Ni$_4$O$_{10}$ self-dope the Ni $d_{x^2-y^2}$ orbital controlling the band renormalization, the spin-fluctuation strength, and thereby the $d$-wave pairing strength through its occupancy. 
The interstitial bands therefore provide a knob for tuning superconductivity without chemical doping, through charge transfer and the resulting modification of spin and charge fluctuations.
\end{abstract}
\maketitle
\newpage

\section{Introduction}
Square-planar nickelates with nominally $d^9$ Ni were proposed as cuprate analogues two decades ago \cite{Anisimov1999,Lee2004}, and their electronic structure has since been compared in detail with that of CaCuO$_2$ \cite{Botana2020}. Superconductivity in this family was discovered only in 2019, at 9--15~K in Sr-doped NdNiO$_2$ thin films \cite{Li2019}, establishing the infinite-layer nickelates as a family of unconventional superconductors. Superconductivity was later found in the nominally undoped parent NdNiO$_2$ \cite{Parzyck2025} and, at ambient pressure, in hole-doped SmNiO$_2$ with a transition near 40~K \cite{Chow2025}. Early calculations had predicted a multiband Fermi surface with off-plane electron pockets \cite{Lee2004}, and later experiments mapped a superconducting dome as a function of Sr content and found evidence for a $d$-wave gap \cite{Zeng2020,Osada2020,Cheng2024}. Transport measurements on optimally doped (Nd,Sr)NiO$_2$ films show a linear-in-temperature resistivity \cite{Lee2023}, and transport phase diagrams reveal anomalous metallicity across the superconducting dome \cite{Hsu2024}. Superconductivity has since been reported in other layered nickelates, including La$_3$Ni$_2$O$_7$~\cite{Sun2023} and La$_4$Ni$_3$O$_{10}$~\cite{Zhu2024} under pressure, placing the nickelates alongside the cuprates as a second family of layered superconductors. In the infinite-layer family, dynamical vertex approximation calculations predict that pressure alone can induce superconductivity in the parent compound without Sr doping \cite{DiCataldo2024}. A recent review summarizes the structural and superconducting systematics of the family \cite{Puphal2025}.

Electronic-structure calculations for $R$NiO$_2$ ($R=$ La, Nd) predict a single Ni $d_{x^2-y^2}$ band and an electron pocket at the Fermi level \cite{Anisimov1999,Lee2004,Nomura2019,Jiang2019,Botana2020,Karp2020}.
X-ray absorption on the parent compound establishes a $3d^9$ configuration with ligand-hole character \cite{Hepting2020}.
Angle-resolved photoemission on superconducting La-based films resolves the Ni $d_{x^2-y^2}$ Fermi-surface sheet \cite{Sun2025}. On NdNiO$_2$, both this sheet and a small electron pocket at the Brillouin-zone (BZ) corner $A$ are resolved \cite{Li2025PRL,Gao2021,Gao2022,Nomura2019}. 
Polarization-dependent and resonant measurements reveal interstitial $s$ character in the pocket, with charge located in the voids between NiO$_2$ planes \cite{Li2025PRL,Gao2021,Gao2022,Nomura2019}. These interstitial states were first predicted in band-structure calculations for NdNiO$_2$ \cite{Nomura2019} and are obstructed atomic states, with their Wannier centers at the empty interstitial sites rather than on the atoms \cite{Gao2021,Gao2022}.
The interstitial orbital hybridizes with rare-earth $5d$ and Ni states \cite{Gu2020}, and its occupation shifts the Ni band away from half filling, so that the parent compound is a self-doped metal rather than a Mott insulator \cite{Nomura2019,Zhang2020}. Dynamical-correlation calculations reproduce the strong Ni-band renormalization observed experimentally \cite{Si2024,Verhoff2026,Lechermann2020}.
The two sets of states play distinct roles: the Ni $d_{x^2-y^2}$ orbital is strongly correlated, whereas the interstitial states control the filling. This separation makes the $d^9$ atomic insulator the natural reference state and motivates effective one- and two-orbital models \cite{Sakakibara2020,Kitatani2020}. A recent comparison of effective models for infinite-layer nickelates finds that the interstitial $s$ band is needed for inter-orbital response functions, while the Ni $d_{x^2-y^2}$ correlations are already captured by a single-band Hubbard model \cite{Zhang2026c}. When the off-plane coupling is suppressed, calculations recover an antiferromagnetic insulator \cite{Jung2022}. Superconductivity therefore emerges from a lightly self-doped $d^9$ atomic insulator, rather than from a doped band insulator, with a $d_{x^2-y^2}$ pairing instability \cite{Wu2020}.

The reduced Ruddlesden--Popper series La$_{n+1}$Ni$_n$O$_{2n+2}$ extends this structural framework to thicker blocks of $n=3$, 4, or 5 square-planar NiO$_2$ planes separated by fluorite-like La$_2$O$_2$ spacers. DFT+DMFT calculations for the $R_{n+1}$Ni$_n$O$_{2n+2}$ series find that the Ni $d_{x^2-y^2}$ orbitals remain strongly correlated across the family while the rare-earth $5d$ states approach the Fermi level and become active for $n\geq4$ \cite{LaBollita2022}. The trilayer La$_4$Ni$_3$O$_8$ develops charge and spin stripe order at 105~K and becomes strongly insulating \cite{Zhang2016,Zhang2019}. Isovalent substitution of Pr or Y for La suppresses the stripes, and weak field-sensitive superconductivity appears near the phase boundary, at about 7~K for Pr and 15~K for Y~\cite{Ahn2026}. Superconductivity has also been found in quintuple-layer Nd$_6$Ni$_5$O$_{12}$ films \cite{Pan2022}, and phase diagrams of multilayer Nd$_{n+1}$Ni$_n$O$_{2n+2}$ films show superconducting domes for $n=4$--$8$ \cite{Pan2026}. The superconducting phase diagram of the finite-layer series has also been calculated with the dynamical vertex approximation \cite{Hausoel2025}. The four- and five-layer La-based members are bulk superconductors: topotactic reduction of La$_5$Ni$_4$O$_{13}$ and La$_6$Ni$_5$O$_{16}$ yields La$_5$Ni$_4$O$_{10}$ and La$_6$Ni$_5$O$_{12}$, respectively \cite{Zhang2026,Shi2026}. Single crystals of La$_5$Ni$_4$O$_{10}$ show an onset at 18.7~K, a superconducting volume fraction above 60\% from zero-field-cooled magnetization, and a specific-heat jump \cite{Zhang2026}. Similarly, superconductivity in La$_6$Ni$_5$O$_{12}$ shows an onset $T_c$ at 18~K \cite{Shi2026}. These similar structures with different superconducting character motivate a study of their subtle similarities and differences.

Here, taking La$_5$Ni$_4$O$_{10}$ as an example, we ask whether this four-layer member inherits the electronic structure of the infinite-layer compounds and how the interstitial states shape its superconductivity. We find that its low-energy bands are reproduced by a stack of four square-planar NiO$_2$ planes, with one Ni $d_{x^2-y^2}$ orbital per plane and one interstitial $s$ orbital in the middle of two neighboring planes. 
The interstitial states act as a charge reservoir that self-dopes the Ni orbitals and modifies their band renormalization. The leading superconducting instability has $d_{x^2-y^2}$ symmetry and is confined mainly to the Ni-derived Fermi-surface sheets. 
Raising the interstitial on-site energy shrinks the electron pocket, increases the Ni $d_{x^2-y^2}$ occupation, and strengthens the calculated pairing instability, so the alignment of the interstitial band provides a route to tune superconductivity in square-planar nickelates.

\section{Results}

\begin{figure}[htbp]
\includegraphics[width=\linewidth]{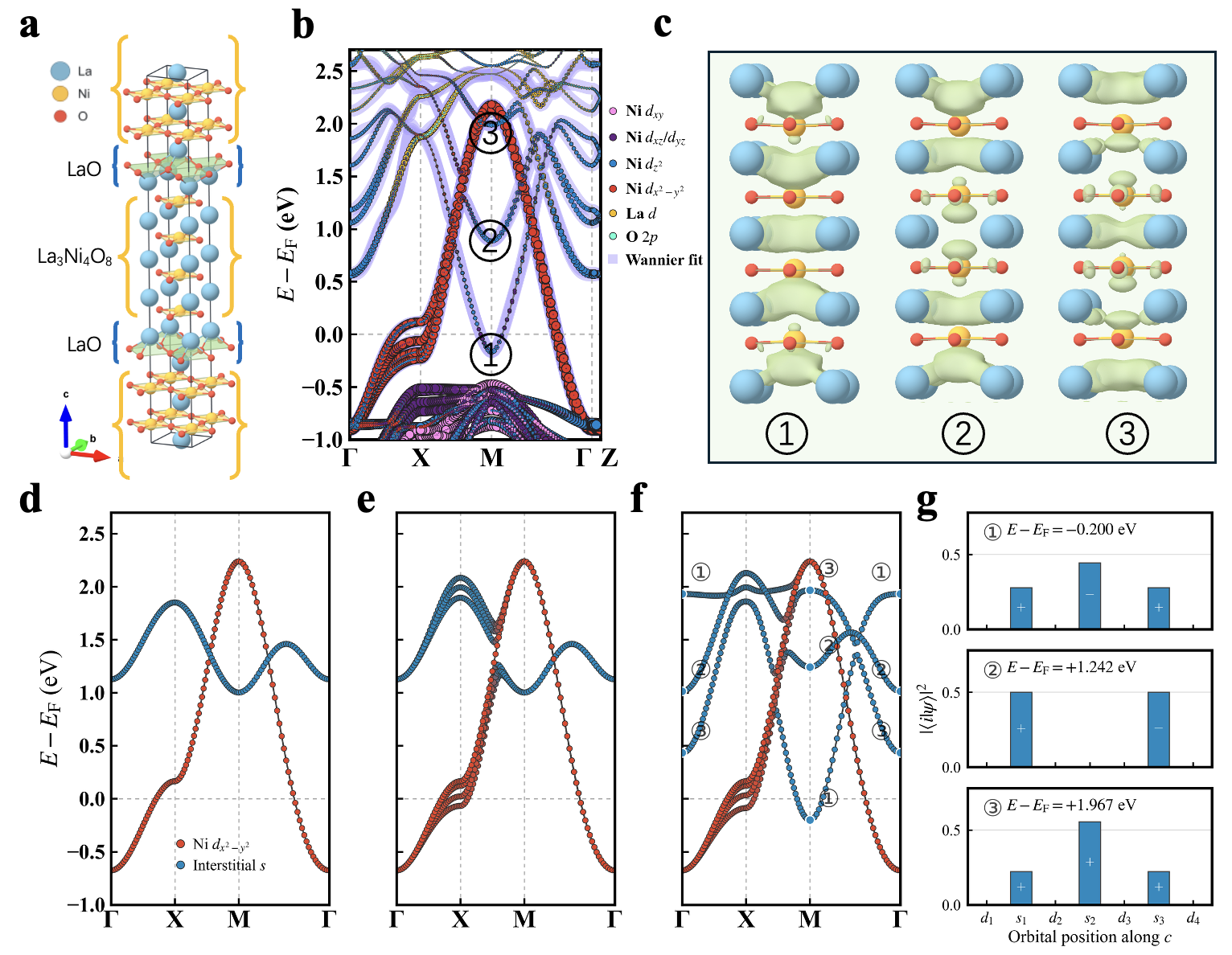}
\caption{\textbf{Crystal and electronic structure of La$_5$Ni$_4$O$_{10}$.} \textbf{a,} The crystal consists of four NiO$_2$ layers alternating with three La layers, forming a La$_3$Ni$_4$O$_8$ block. Adjacent blocks are separated by a La$_2$O$_2$ layer and shifted laterally by $(1/2,1/2,0)$.
\textbf{b,} DFT band structure shows four dominant Ni $d_{x^2-y^2}$ bands at the Fermi level and three bands equally spaced by roughly 1~eV at $M$.
\textbf{c,} Spatial charge distribution (light green surface) of the three bands at $M$, showing charge accumulation vertically between neighboring Ni sites where no atom is located.
\textbf{d,} Tight-binding model containing one $d_{x^2-y^2}$ orbital and one interstitial $s$ orbital with no hybridization between them, which captures the essential features of the infinite-layer nickelates.
The relevant model parameters are same as the ones in \textbf{f} but with only in-plane hoppings of $d$-$d$ and $s$-$s$.
\textbf{e,} Stacking four NiO$_2$ layers of the model in \textbf{d} and adding $d$--$s$ hybridization reproduces the band splitting at $X$ and the degeneracy along $M$--$\Gamma$ of the $d_{x^2-y^2}$ orbitals.
\textbf{f,} Including direct $s$-$s$ hopping splits the interstitial $s$ bands, resembling the DFT low-energy electronic structure.
\textbf{g,} Interstitial $s$ weights of the three bands at $M$, in agreement with the DFT results in \textbf{c}.}
\label{Figure-1}
\end{figure}

\textit{Crystal and electronic structure:} La$_5$Ni$_4$O$_{10}$ crystallizes in the body-centered tetragonal space group $I4/mmm$ (No.~139), with theoretically relaxed lattice parameters $a=b=3.956$~\AA\ and $c=33.144$~\AA . 
The in-plane lattice constant is similar to the experimental value 3.9608(2), but $c$ is slightly larger than 32.752(3)~\cite{Zhang2026}. 
Along $c$, four square-planar NiO$_2$ planes alternate with three La planes to form a La$_3$Ni$_4$O$_8$ block (Fig.~\ref{Figure-1}\textbf{a}).
Adjacent blocks are shifted by $(\tfrac12,\tfrac12)$ in plane and separated by fluorite-like La$_2$O$_2$ layers.
Ni in the inner/outer NiO$_2$ planes occupy distinct $4e$ sites, each with a separate in-plane O $8g$ site. The central and outer La planes of a block are at $2b$ and $4e$ sites, respectively, and the spacer contains La at a further $4e$ site and O at $4d$ \cite{Wyckoff139}.
The three apical-O positions at the Ni--Ni midpoints are vacant: the central one is the $2a$ site $(0,0,0)$, and the outer two form a $4e$ pair at $(0,0,\pm0.1005)$. Each Ni is therefore coordinated by four in-plane O atoms, reflecting the structural characteristics of the infinite-layer nickelates. Our calculations consider the hydrogen-free limit; topotactic hydrogen can occupy these vacant sites and change the Ni valence \cite{Si2020}.
Density-functional theory (DFT) predicts four dispersive bands with dominant Ni $d_{x^2-y^2}$ character at the Fermi level (Fig.~\ref{Figure-1}\textbf{b}). A small electron pocket at $M$ resembles the $A$ pocket of the infinite-layer nickelates \cite{Li2025PRL,Gao2021,Gao2022,Nomura2019}.
Band-resolved charge densities reveal that the electron pocket at $M$ originates from interstitial states located in the voids around the vacant apical-O sites (Fig.~\ref{Figure-1}\textbf{c}).
The three states are spaced by about 1~eV at $M$, and the lowest one is below the Fermi level.

The multiple Ni $d_{x^2-y^2}$ and interstitial bands can be understood simply as a four-layer stack of the infinite-layer NiO$_2$ planes.
To see this, we extend the two-orbital model of the infinite-layer electronic structure to an open stack of four Ni $d_{x^2-y^2}$ orbitals and one interstitial $s$ orbital centered on each vacant apical site between the four NiO$_2$ layers (Fig.~\ref{Figure-1}\textbf{d}).
The effective two-band model of the infinite-layer nickelates is constructed with in-plane nearest-neighbor (NN) and next-nearest-neighbor (NNN) $d$--$d$ and $s$--$s$ hopping.
The hopping amplitudes are chosen so that the resulting dispersion (Fig.~\ref{Figure-1}\textbf{f}) largely reproduces the DFT band structure.
At this stage the Ni $d_{x^2-y^2}$ and interstitial $s$ orbitals are uncoupled and only overlap in energy (Fig.~\ref{Figure-1}\textbf{d}).
Extending this monolayer two-band model to four layers leaves the band dispersion unchanged but simply increases the degeneracy of each band from one to four.
Next, we include the $d$--$s$ hybridization, whose leading term is proportional to $(\cos k_x - \cos k_y)$.
The $d$--$s$ hybridization splits the Ni bands near $X$ (Fig.~\ref{Figure-1}\textbf{e}).
The same coupling also removes the degeneracy of the interstitial bands at $X$.
To account further for the splitting of the interstitial bands, we include direct $s$--$s$ hopping, whereas direct $d$--$d$ hopping is disfavored by the in-plane character of the $d_{x^2-y^2}$ orbital.
Direct hopping between the interstitial orbitals splits the three levels at $M$ and lowers the bottom branch below the Fermi level (Fig.~\ref{Figure-1}\textbf{f}).
Details of the model construction are given in Supplementary Section I.
This model reproduces both sets of DFT bands and the orbital weights at $M$ (Fig.~\ref{Figure-1}\textbf{g}), therefore establishing La$_5$Ni$_4$O$_{10}$ as a four-layer stack of infinite-layer NiO$_2$ planes.
We therefore expect similar band-selective renormalization and superconductivity in both compounds.

\textit{Band renormalization tuned by the interstitial states:} Selective band renormalization at the Fermi surface is a hallmark of the infinite-layer nickelates. The Ni $d_{x^2-y^2}$ band is moderately renormalized by electronic correlations, with an effective-mass factor of 2--3, whereas the interstitial band remains essentially unchanged from DFT \cite{Li2025PRL,Gao2021,Gao2022,Nomura2019}. In La$_5$Ni$_4$O$_{10}$, the stacking further distinguishes the two inner NiO$_2$ planes from the two outer ones through their local chemical environment. The inner planes are sandwiched symmetrically between La planes, whereas the outer planes experience different La environments above and below, which slightly modifies the screening of the local Coulomb interaction.
After downfolding the DFT low-energy bands onto a nine-orbital tight-binding model with four Ni $d_{x^2-y^2}$ and five interstitial $s$ orbitals (see Supplementary Section II), we estimate the Coulomb parameters within the \textit{ab initio} constrained random-phase approximation (cRPA).
We obtain $U=2.34$ and $2.14$~eV for the outer and inner Ni $d_{x^2-y^2}$ orbitals, respectively, confirming their different dielectric environments.

\begin{figure}[htbp]
\centering
\includegraphics[width=\linewidth]{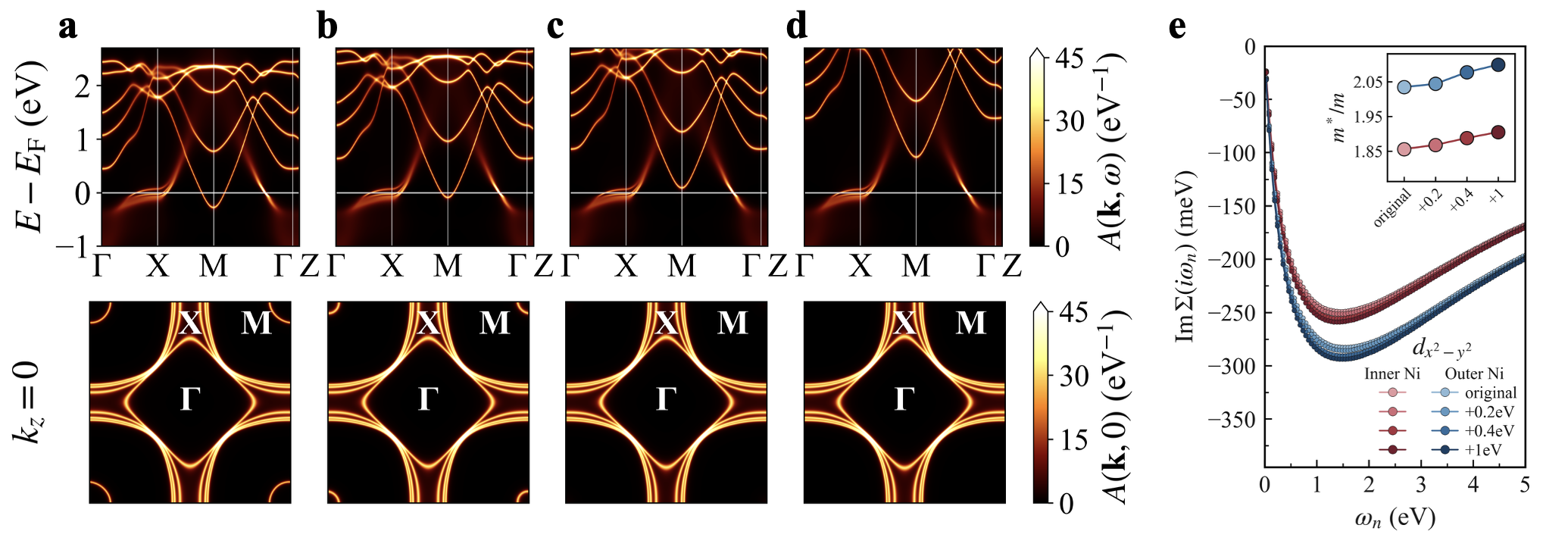}
\caption{\textbf{Correlated electronic structure and band renormalization.} \textbf{a--d,} Correlated spectral functions and the corresponding Fermi surfaces for the pristine compound (\textbf{a}) and for interstitial on-site energies shifted by 0.2, 0.4, and 1.0~eV (\textbf{b}--\textbf{d}). All interstitial states move up in energy and the electron pocket at $M$ gradually disappears.
\textbf{e,} Imaginary part of the impurity self-energy for the inner and outer Ni $d_{x^2-y^2}$ orbitals.
The outer orbitals are more strongly correlated because of their larger cRPA $U$ values.
The inset shows the effective-mass enhancement as the interstitial band moves away from the Fermi level.
Shifting away the interstitial bands enhances band renormalization of the $d_{x^2-y^2}$ bands, as seen from the enlarged self-energy and effective mass.}
\label{Figure-2}
\end{figure}

With this model and the cRPA values of $U$ for the Ni $d$ orbitals, we examine the band renormalization of the four Ni $d$ orbitals and the correlated Fermi surface using dynamical mean-field theory (DMFT). The DFT+DMFT results are shown in Fig.~\ref{Figure-2}\textbf{a}. The overall band structure resembles that of DFT, but the Ni $d_{x^2-y^2}$ bands are renormalized by electronic correlations, as indicated by the effective mass in the inset of Fig.~\ref{Figure-2}\textbf{e}. The impurity self-energies of the inner and outer Ni $d$ orbitals differ because the two groups experience different local Coulomb interactions. The weaker electronic screening of the outer Ni $d$ bands gives a larger Coulomb repulsion and hence a stronger band renormalization than for the inner orbitals.

To examine the role of the interstitial states, we artificially raise their energy levels in the nine-orbital tight-binding model so that the electron pocket at $M$ moves gradually away from the Fermi level.
Relative to Fig.~\ref{Figure-2}\textbf{a}, the interstitial $s$ level is raised by 0.2, 0.4, and 1.0~eV in Figs.~\ref{Figure-2}\textbf{b}, \textbf{c}, and \textbf{d}, respectively. With the interaction strength fixed at that of the pristine compound, the correlated electronic structure remains similar, but the lowest interstitial band gradually moves away.
The corresponding Fermi surface shows that the electron pocket shrinks and finally disappears.
As the interstitial band moves away, the self-energy grows, indicating enhanced band renormalization of the Ni $d$ bands, consistent with the increase of effective mass shown in the inset of Fig.~\ref{Figure-2}\textbf{e}. Moving the interstitial bands away from the Fermi level thus enhances the electronic correlations of the Ni $d$ bands in La$_5$Ni$_4$O$_{10}$.

\begin{figure}[htbp]
\centering
\includegraphics[width=\linewidth]{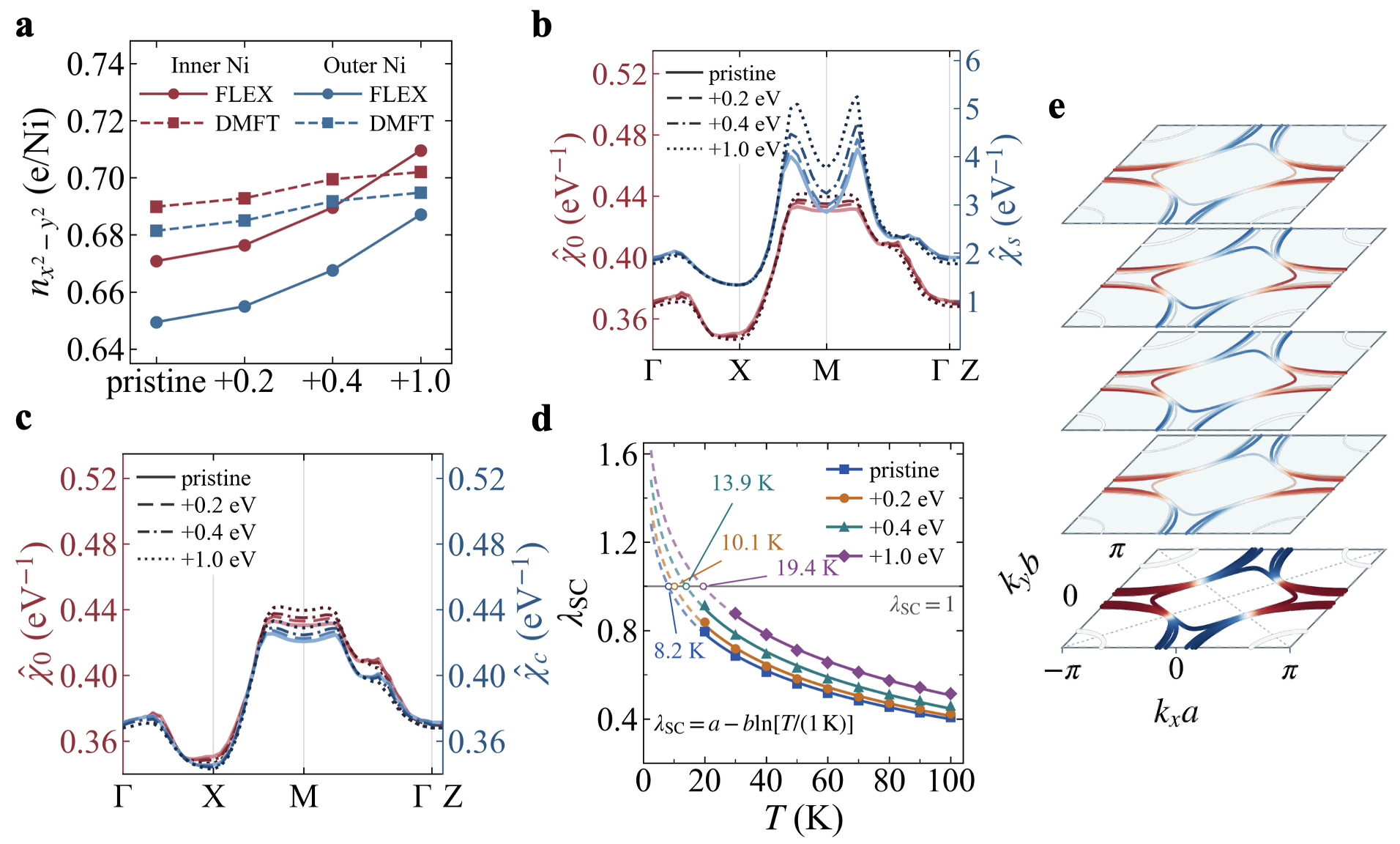}
\caption{\textbf{Tuning the interstitial states enhances charge and spin fluctuations and strengthens superconductivity.} \textbf{a,} Ni $d_{x^2-y^2}$ electron occupancy $n_{x^2-y^2}$ for the inner and outer Ni orbitals versus interstitial level, obtained from DMFT and FLEX, consistently indicates the increase of $d$ occupancy upon the shift of interstitial bands.
\textbf{b,} Bare (red curves) and dressed (blue curves) charge susceptibilities $\hat{\chi}_0$ and $\hat{\chi}_c$.
\textbf{c,} Same as \textbf{b}, but for the spin susceptibility $\hat{\chi}_s$.
\textbf{d,} Leading eigenvalue $\lambda_{\mathrm{sc}}$ of the singlet channel versus temperature for four interstitial levels.
Arrows mark $T_{\mathrm{c}} = 8.2$, 10.1, 13.9, and 19.4~K for the pristine, +0.2, +0.4, and +1~eV cases.
\textbf{e,} The $d_{x^2-y^2}$ pairing symmetry of the pristine compound at each NiO$_2$ layer (1--4 layers from top to bottom) and the joint pairing strength in the last row. }
\label{Figure-3}
\end{figure}

\textit{Superconductivity:}
In the infinite-layer nickelates, the interstitial band self-dopes the Ni $d$ bands, pushing them closer to half filling.
In La$_5$Ni$_4$O$_{10}$, raising the interstitial level transfers electrons from the interstitial bands to the Ni $d_{x^2-y^2}$ orbitals, which increases the occupancy of the inner and outer orbitals from 0.69 and 0.68 to 0.70 and 0.695, respectively (Fig.~\ref{Figure-3}\textbf{a}).
The increased occupancy of the Ni $d_{x^2-y^2}$ orbitals toward half filling thus enhances their band renormalization, even though the Coulomb parameters are the same in all calculations.
This charge self-doping from the interstitial bands is expected to affect the charge and spin fluctuations, and hence superconductivity. To address this, in particular the transition temperature and pairing symmetry, we employ the fluctuation-exchange approximation (FLEX), a self-consistent conserving approximation that treats charge, spin, and pairing fluctuations on equal footing.

We first apply FLEX and compare the resulting occupancy with that from DMFT (Fig.~\ref{Figure-3}\textbf{a}). Although FLEX is a weak-coupling approximation, it yields an increase from 0.67 and 0.65 to 0.71 and 0.687 for the inner and outer orbitals, qualitatively consistent with DMFT (from 0.69 and 0.68 to 0.70 and 0.695). The two methods give different amounts of charge transfer, but both show that the Ni $d_{x^2-y^2}$ occupancy increases as the interstitial bands are raised in energy.
Having established this charge transfer, we next calculate the dressed susceptibilities:
\begin{align}
\hat{\chi}^{\mathrm{S}}(q)
=\left[\hat{I}-\hat{\chi}^0(q)\hat{U}^{\mathrm{S}}\right]^{-1}
\hat{\chi}^0(q), \quad
\hat{\chi}^{\mathrm{C}}(q)
=\left[\hat{I}+\hat{\chi}^0(q)\hat{U}^{\mathrm{C}}\right]^{-1}
\hat{\chi}^0(q),
\end{align}
where $\hat{U}^{\mathrm{S}}$ and $\hat{U}^{\mathrm{C}}$ are the interaction matrices in the spin and charge channels, respectively, and $\hat{\chi}^0(q)$ is the bare particle-hole susceptibility.
The effective pairing potential in the singlet channel is obtained from crossing symmetry of the two-particle vertex,
\begin{align}\label{Eq:pairing}
\hat{V}^{\mathrm{s}}(q)
={}\frac{3}{2}\hat{U}^{\mathrm{S}}
\hat{\chi}^{\mathrm{S}}(q)\hat{U}^{\mathrm{S}}
-\frac{1}{2}\hat{U}^{\mathrm{C}}
\hat{\chi}^{\mathrm{C}}(q)\hat{U}^{\mathrm{C}} +\frac{1}{4}
(3\hat{U}^{\mathrm{S}}+\hat{U}^{\mathrm{C}})\;,
\end{align}
so that spin and charge fluctuations provide the pairing glue.
Upon shifting the interstitial bands, the charge susceptibility remains nearly unchanged and is only slightly smaller than the bare one (Fig.~\ref{Figure-3}\textbf{b}).
In contrast, the spin fluctuations are much stronger (Fig.~\ref{Figure-3}\textbf{c}).
$\hat{\chi}^{\mathrm{S}}(q)$ is an order of magnitude larger than the bare one and develops two additional peaks around $M$.
As the interstitial bands shift upward, $\hat{\chi}^{\mathrm{S}}(q)$ is further enhanced.
The pairing potential in Eq.~\eqref{Eq:pairing} is therefore dominated by spin fluctuations, consistent with the spin-fluctuation mechanism established for the infinite-layer nickelates \cite{Held2022,Worm2024}.
Solving the linearized Eliashberg equation yields the leading eigenvalues shown in Fig.~\ref{Figure-3}\textbf{d}.
We find that the leading pairing instability always has $d_{x^2-y^2}$ symmetry (Fig.~\ref{Figure-3}\textbf{e}) and that $T_c$ increases as the interstitial bands shift upward.
Thus, we conclude that, with additional charge transferred to the Ni $d_{x^2-y^2}$ orbital, the spin fluctuations are enhanced (Fig.~\ref{Figure-3}\textbf{c}) and, consequently, $T_c$ increases (Fig.~\ref{Figure-3}\textbf{d}).

\section{Discussion and conclusions}

Viewing La$_5$Ni$_4$O$_{10}$ as a four-layer stack of the infinite-layer nickelates not only helps to understand its low-energy electronic structure but also reveals the essential role of the interstitial bands in superconductivity.
Placing La$_5$Ni$_4$O$_{10}$ in the nickelate family sharpens this picture. The apical-oxygen-free members share the square-planar NiO$_2$ plane but differ in how many interstitial states lie near the Fermi level and in the resulting Ni filling. In the infinite-layer compounds, a single interstitial band self-dopes the Ni $d_{x^2-y^2}$ orbital to $n\approx0.8$--$0.85$ \cite{Nomura2019,Zhang2026b} and supports $d$-wave superconductivity at 9--15~K \cite{Li2019,Cheng2024}.
In the five-layer member La$_6$Ni$_5$O$_{12}$, DMFT for its Nd analogue gives $n\approx0.80$ \cite{Worm2022}, bulk superconductivity experimentally appears at 18~K \cite{Shi2026}, and model calculations for the five-layer Hubbard model give a leading $d_{x^2-y^2}$ instability from spin fluctuations, with electron--phonon coupling competing with it \cite{Shao2026}.
La$_5$Ni$_4$O$_{10}$ has $n\approx0.68$--$0.69$ in our DMFT calculations and experimentally superconducts at 18.7~K \cite{Zhang2026}.
La$_4$Ni$_3$O$_8$, by contrast, shows no interstitial pocket in DFT; its $d_{x^2-y^2}$ filling is higher, $n\approx0.87$ \cite{Zhang2026b}, and the compound is a stripe-ordered insulator at 105~K \cite{Zhang2016}, with only weak, nonpercolating superconductivity under Pr or Y substitution \cite{Ahn2026}.

This sequence suggests that the interstitial reservoir, rather than the Ni filling alone, keeps the apical-oxygen-free nickelates at the boundary between superconductivity and competing orders. Removing the reservoir, as in La$_4$Ni$_3$O$_8$, raises $n$ toward half filling and brings the stripe instability to the fore. 
Occupying the interstitial bands, as in La$_6$Ni$_5$O$_{12}$ and La$_5$Ni$_4$O$_{10}$, sustains the charge and spin fluctuations and lets superconductivity dominate. The presence of an interstitial Fermi surface, not the value of $n$ alone, therefore determines which ground state is realized.

Furthermore, the structural similarity of La$_4$Ni$_3$O$_8$, La$_5$Ni$_4$O$_{10}$, and La$_6$Ni$_5$O$_{12}$ to the infinite-layer compounds, despite their different $T_c$, identifies the interstitial bands and the number of NiO$_2$ layers as additional tuning parameters. 
The structural principle, i.e. viewing La$_5$Ni$_4$O$_{10}$ as a four-layer stack of infinite-layer nickelates, applies to the other reduced Ruddlesden--Popper members, so their low-energy physics follows from the two-orbital model of the infinite-layer compounds. The interstitial states are therefore an active control parameter: their position relative to $E_F$ sets the Ni $d_{x^2-y^2}$ filling, the band renormalization, the spin-fluctuation strength, and hence the pairing strength. These tuning axes add to the doping, interaction strength, and Fermi-surface warping that control $T_c$ in the single-band Hubbard model \cite{Kitatani2023}.

Finally, the interstitial states may play a similar role in the Ruddlesden--Popper members with apical oxygen, even though these follow a different route.
In La$_3$Ni$_2$O$_7$ and La$_4$Ni$_3$O$_{10}$, the apical O occupies the site that hosts the interstitial $s$ orbital of the infinite-layer structure and brings Ni $d_{z^2}$ to the Fermi level, so the $d_{x^2-y^2}$ occupancy drops to $\approx0.4$--$0.5$ in a formal $e_g$ count and the pairing is commonly discussed in terms of an $s_\pm$ state \cite{Sun2023,Zhu2024,Luo2023}.
The reservoir is then supplied by the La $5d$ and $6s$ states of the rocksalt layer: these cross $E_F$, hybridize with Ni $d_{z^2}$, and produce the large $\gamma$ pocket that dominates the normal-state Fermi surface \cite{Christiansson2023,Li2024}.
Experimentally, this pocket and the multiband transport characterize the normal state from which superconductivity emerges once pressure suppresses the competing density-wave order, at about 80~K in La$_3$Ni$_2$O$_7$ \cite{Sun2023} and 30~K in La$_4$Ni$_3$O$_{10}$ \cite{Zhu2024}.
The interstitial reservoir therefore persists across the family, but its character changes from a pure $s$ state to a La $5d$--$d_{z^2}$ hybrid, and with it the pairing channel changes from $d$-wave to $s_\pm$.

\textit{Note:} The superconductivity recently found in Pr/Y-substituted La$_4$Ni$_3$O$_8$ and in bulk La$_6$Ni$_5$O$_{12}$ has been studied theoretically \cite{Zhang2026b,Shao2026}.
Both studies find a leading $d_{x^2-y^2}$ pairing instability driven by spin fluctuations.

\medskip

\noindent\textbf{Acknowledgements}\par\nopagebreak[4]
This work was supported by the National Natural Science Foundation of China (12574271, 92365204), the National Key R\&D Program of China (No. 2022YFA1402703).
Part of the calculations were performed at the HPC Platform of ShanghaiTech University Library and Information Services, and the School of Physical Science and Technology.


\newpage

\clearpage
\newpage

\clearpage
\newpage

\clearpage
\newpage

\bibliography{ref}

\end{document}